\documentclass[final,times,1p]{elsarticle} 
\usepackage{amssymb}
\usepackage{amsmath}
\usepackage{xurl}
\usepackage{tikz}
\usepackage{soul}
\usepackage{longtable}
\usetikzlibrary{arrows.meta}
\usepackage{hyperref}
\usepackage{setspace} 

\usepackage{xcolor}
\usepackage[draft]{changes}
\definechangesauthor[color=red]{JR}
\definechangesauthor[color=blue]{SD}

\journal{Physica A: Statistical Mechanics and its Applications}

\begin{document}

\begin{frontmatter}

\title{Beyond classical diffusion: Do quantum walks improve the characterization of option prices?}

\author[inst1,inst2]{Stijn De Backer}
\ead{stijn.debacker@ugent.be}

\affiliation[inst1]{organization={Department of Physics and Astronomy, Ghent University},
            addressline={Proeftuinstraat 86}, 
            city={Ghent},
            postcode={9000}, 
            country={Belgium}}

\affiliation[inst2]{organization={Department of Economics, Ghent University},
            addressline={Tweekerkenstraat 2}, 
            city={Ghent},
            postcode={9000}, 
            country={Belgium}}
            
\author[inst1]{Jan Ryckebusch}
\author[inst2]{Koen Schoors}

\begin{abstract}
Accurate long-term option pricing is crucial for the reliable valuation and risk management of options with extended times to expiration spanning several months or years. It is commonly assumed that option prices can be modeled using classical Gaussian dynamics for the temporal evolution of the underlying asset price. In a detailed data analysis, we explore whether discrete-time quantum walks can improve the modeling of option pricing curves. To this end, the quantum walk model is fitted to 612 option pricing curves across 49 assets, with times to expiration ranging from 1 to 920 days. For times to expiration exceeding 200 days, the quantum walk model outperforms its classical counterpart in 67.72\% of the analyzed cases. At shorter times to expiration, quantum walks do not provide a substantially improved framework over their classical counterpart. The increasing entropy of entanglement at longer times to expiration further suggests that the improved performance may be associated with stronger correlations between the modeled price dynamics and the internal coin dynamics. These results indicate that discrete-time quantum walks provide a promising framework for long-term option pricing and motivate further investigation of their use in financial modeling.
\end{abstract}




\end{frontmatter}

\section{Introduction}
\label{section:introduction}
Options are financial derivatives that give the holder the right, but not the obligation, to buy or sell an underlying asset at a predetermined price (the strike price) on or before a specified date~\citep{hull2018options}. Accurate option pricing models are essential for fair valuation, risk management, and informed trading decisions in financial markets. Moreover, accurate models of the option market can help to reveal market expectations of future price movements, for example through implied volatility, which reflects expectations of future price uncertainty.

In this paper, we investigate the potential of the discrete-time quantum walk to model option pricing curves. The discrete-time quantum walk can be looked upon as the quantum counterpart of the classical random walk~\citep{venegas2012quantum}. In a classical random walk, a stochastic coin toss determines the direction of each step, with the resulting displacement in position space serving as a proxy for asset price movements in financial modeling. The temporal evolution in the quantum walk is governed by a unitary step operator acting on the position and internal coin degrees of freedom. The quantum walk evolves in a superposition of all possible paths, giving rise to probability distributions that can differ substantially from those of classical random walks. References~\citep{orrell2020quantummathsbook, orrell2021quantumwalkarticle} pioneered the application of quantum walks in the context of option pricing. These seminal works focused on one specific parameterization of the quantum walk based on the Hadamard coin operator and a single symmetric initial configuration. Accordingly, the full modeling capacity of discrete-time quantum walks for option pricing remained unexplored. Furthermore, the model proposed in Refs.~\citep{orrell2020quantummathsbook, orrell2021quantumwalkarticle} was not accompanied by a detailed data analysis to assess its performance on option market data. The goal of this paper is to extend the scope and consider a more general parameterization of the quantum walk, thereby enhancing its modeling capacity. Moreover, we apply the model to real option market data, assessing its performance across different times to expiration.

Quantum walks distinguish themselves from classical diffusion processes primarily through the emergence of interference effects, through which bimodal and asymmetric probability distributions can be generated~\citep{chandrashekar2008optimizing, debacker2025on}. Multiple studies have demonstrated the presence of bimodality and asymmetry in empirical option-implied risk-neutral probability densities~\citep{melick1997recovering, frachot1999multimodal, guo2001maximum, schittenkopf2001risk, dennis2002risk, ziegler2002state, malz2014simple, fengler2015semi, taylor2019bankruptcy}. This serves as a motivation to investigate whether the discrete-time quantum walk is able to effectively model option prices.

In the same context, Refs.~\cite{zhan2025modeling, debacker2026characterizing} showed that at sufficiently long time scales return distributions can exhibit pronounced asymmetry or bimodality. This is particularly relevant for pricing options with extended lifespans, for which a realistic model of expected price movements should capture the observed features of long-term price dynamics. Moreover, Ref.~\citep{debacker2026characterizing} showed that the discrete-time quantum walk can adequately capture these empirical features, motivating its extension to option pricing.

\begin{figure}[htbp]
\begin{center}
\includegraphics[width=0.5\textwidth,height=2cm,keepaspectratio,angle=0,scale=2.4]{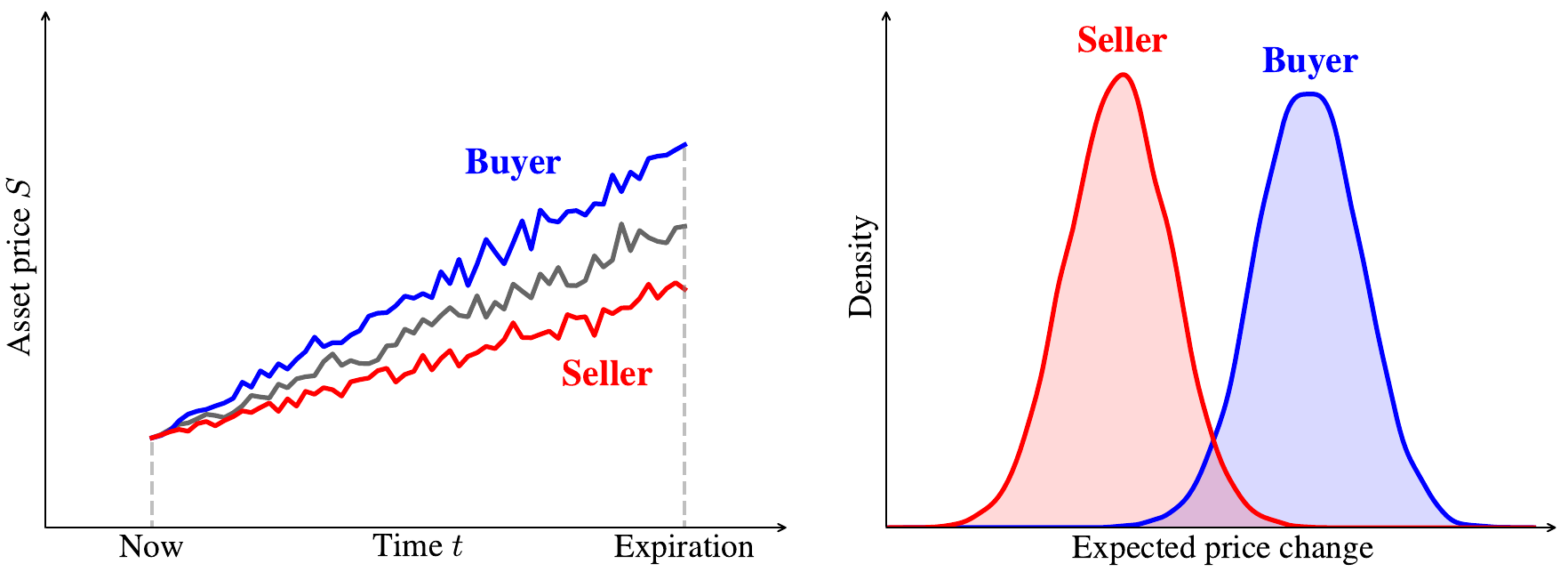}
\caption{\em Illustration of diverging expectations among call option buyers (blue) and sellers (red), with the gray line representing the conventional single-path (unimodal) expectation typically assumed.}
\label{FigureIllustration}
\end{center}
\end{figure}

There is an additional intuitive argument supporting the use of a bimodality-generating diffusion process to model the underlying asset dynamics in option pricing, particularly at long time horizons. Real-world option prices emerge from the interaction of buyers and sellers in the market, with bid and ask prices reflecting their expectations about future price movements of the underlying asset~\citep{orrell2020quantummathsbook, orrell2021quantumwalkarticle}. For a call option, for instance, a buyer may anticipate a substantial increase in the underlying asset price, while a seller may hold a more bearish view. The diverging expectations among buyers and sellers are illustrated in Fig.~\ref{FigureIllustration}. The superposition of different expectations among buyers and sellers may result in a distribution of expected price changes that exhibits bimodality rather than a simple Gaussian shape.

The econophysics literature has seen growing interest in quantum-inspired approaches to finance and economics~\citep{orrell2020quantummathsbook, orrell2021quantumwalkarticle, segal1998black, haven2002discussion, schaden2002quantum, shi2006does, choustova2007quantum, ataullah2009wave, zhang2010quantum, meng2015quantum, khrennikova2016application, Meng2016quantum, gao2017quantum, nasiri2018impact, arraut2019connection, orrell2020quantumsupply, sarkissian2020quantum, bhatnagar2022quantum, Orrell2022MoneyMagic, ahn2024business, pires2024synthetic, leber2025quantum, bachtis2026modeling, lomoc2026history}. This interest is driven in part by the prospect of implementing the underlying quantum algorithms on quantum computing devices. In this context, the recent review~\citep{gomez2022survey} highlights financial derivative pricing and probability distribution generation as two major applications of quantum computing in finance. The present study aims to contribute to this particular research line. Another advantage of a quantum framework is that it provides access to quantum information measures that are not directly applicable in a classical setting. These measures may provide complementary insights into financial uncertainty and risk. Examples include the von Neumann entropy and the entropy of entanglement. It is important to stress that modeling option prices using a quantum physics-inspired model does not imply that the underlying financial dynamics are inherently quantum mechanical or share physical characteristics with microscopic quantum systems. The quantum walk model used in this work provides a dynamical framework capable of generating asymmetric and bimodal distributions through interference effects~\citep{debacker2026characterizing}, thereby allowing for a richer representation of asset price dynamics.

In this paper, American call-type option pricing curves are reproduced by modeling the expected price changes of the underlying asset at expiration using discrete-time quantum walk distributions. To assess the model's performance across different time scales, the analysis is performed for times to expiration ranging from one day to 920 days. Particular attention is paid to longer time scales, where Gaussian price dynamics, for example in geometric Brownian motion or classical random walks, are commonly assumed in traditional option pricing models~\citep{ziemann2021physics}. This is exemplified in the well-known Black--Scholes model~\citep{BlackScholes1973pricing}, which is widely used for the computation of implied volatilities. Therefore, the performance of the quantum walk model is benchmarked against the corresponding classical random walk. Furthermore, we examine how the quantum walk parameters evolve with increasing time to expiration. Finally, it is explored how entropic measures can capture financial uncertainty and risk across different time scales.

In the current analysis, we focus on quantum walks without decoherence effects, as decoherence gradually drives the resulting distributions toward their classical counterparts and obscures their distinctive quantum features~\citep{mackay2002quantum, brun2003quantumDecoherentCoins, brun2003quantumManyCoins, romanelli2005decoherence, romanelli2011coinflipping, ishak2021entropy}. Moreover, the decoherence-inducing algorithms introduce stochastic elements into the quantum walk, whereas the evolution of the unitary quantum walk yields fully deterministic probability distributions. A more detailed discussion of these considerations can be found in Ref.~\citep{debacker2026characterizing}.

The structure of this paper is as follows. In Sect.~\ref{Section:QuantumWalkModel}, we provide a concise review of the quantum walk algorithm, its associated model for the temporal evolution of financial asset prices, and its application to option pricing. In Sect.~\ref{Section:Methodology}, we outline the methodology to reproduce the empirical option pricing curves using probability distributions resulting from quantum walks. Section~\ref{Section:Results} presents and discusses the results of this analysis. Section~\ref{Section:Conclusions} summarizes our main conclusions and provides an outlook for future work.

\section{Quantum walk model}   \label{Section:QuantumWalkModel}
\subsection{Discrete-time quantum walk}    \label{Section:DiscreteTimeQuantumWalk}
We first review the discrete-time quantum walk algorithm~\citep{venegas2012quantum, aharonov1993quantum, kempe2003quantum}, with a particular focus on the parameters that govern its dynamics and initial condition.

The state of the quantum walk system lies in the Hilbert space $\mathcal{H} \equiv \mathcal{H}_C \otimes \mathcal{H}_P$, where the two-dimensional coin space $\mathcal{H}_C$ is spanned by the two spin-1/2 states 
\begin{equation}
    \left| \uparrow \right\rangle = \begin{pmatrix} 1 \\ 
    0
\end{pmatrix},~ \left| \downarrow \right\rangle = \begin{pmatrix} 0 \\ 
1
\end{pmatrix}~,
\end{equation}
and the position space $\mathcal{H}_P$ is spanned by a discrete set of the position basis states $\{ \vert j \in \mathbb{Z} \rangle \}$. 

Without loss of generality, the parameterization of the initial coin state is given by the Bloch sphere representation
\begin{equation}    \label{EqInitialCondition}
    \vert \psi (n=0) \rangle = \left[ \cos{(\omega / 2)} \left| \uparrow \right\rangle + \exp{\left( i \phi \right)} \sin{(\omega / 2)} \left| \downarrow \right\rangle \right] \otimes \vert j = 0 \rangle ~,
\end{equation}
where $\phi \in [0, 2 \pi[$ and $\omega \in [0, \pi]$ are the initial condition parameters. Note that the position of the quantum walk is initialized at $j = 0$.

Starting from the initial state of Eq.~(\ref{EqInitialCondition}), the quantum walk evolves in discrete time steps through the iterative application of the unitary operator 
\begin{equation}    \label{EqOperatorV}
   \widehat{V} = \widehat{T} \cdot (\widehat{C} \otimes \widehat{\mathbb{I}}_{P})~,
\end{equation}
where $\widehat{C}$ is the quantum coin toss operator in coin space, $\widehat{\mathbb{I}}_{P}$ is the identity operator in position space, and $\widehat{T}$ is the conditional translation operator. The most general quantum coin toss operator $\widehat{C}$ for a quantum walk initialized at position $j = 0$ is given by the $2\times2$ matrix~\citep{debacker2025on}
\begin{equation} \label{EqSU2coinDefinition}
    U_{\eta,\theta} = \begin{pmatrix}
  \textrm{e}^{i\eta} \cos{\theta} & \sin{\theta} \\ 
  \sin{\theta} & -\textrm{e}^{-i\eta} \cos{\theta}
\end{pmatrix}~,
\end{equation}
where the angles $\eta \in [0, 2 \pi[$ and $\theta \in [0, \pi/2]$ are referred to as the coin parameters. The conditional translation operator $\widehat{T}$ couples the outcome of the coin toss to shifts in position space
\begin{equation} \label{EqDefinitionTranslation}
    \widehat{T} = \left[ \left| \uparrow \right\rangle \left\langle \uparrow \right| \otimes \left( \sum_{j \in \mathbb{Z}} \vert j + 1 \rangle \langle j \vert \right) \right] + \left[ \left| \downarrow \right\rangle \left\langle \downarrow \right| \otimes \left( \sum_{j \in \mathbb{Z}}  \vert j - 1 \rangle \langle j \vert \right) \right]~,
\end{equation}
increasing (decreasing) the position of the up (down) component by one unit.

After $n$ discrete time steps, the system's state can be written as 
\begin{equation}   \label{EqWaveFunction}
    \vert \psi (n) \rangle = \widehat{V}^n \vert \psi (n=0) \rangle = \sum_{j = - n}^{ + n} \Bigl( a_j(n) \left| \uparrow \right\rangle + b_j(n) \left| \downarrow \right\rangle \Bigr) \otimes \vert j \rangle ~,
\end{equation}
where $a_j(n)$ and $b_j(n)$ denote the complex amplitudes of the up and down components at position $j$, respectively. The probability of finding the walker at position $j$ after $n$ time steps is 
\begin{equation}    \label{EqProbabilityQuantumWalk}
    P_j(n) = | \langle j \vert \psi(n) \rangle |^2 = | a_{j}(n) | ^2 + | b_{j}(n) | ^2 ~.
\end{equation}
Asymmetric and bimodal probability distributions can be obtained across a broad range of values of the quantum coin parameters ($\eta$, $\theta$) in Eq.~(\ref{EqSU2coinDefinition}) and the initial condition parameters ($\phi$, $\omega$) in Eq.~(\ref{EqInitialCondition})~\citep{chandrashekar2008optimizing, debacker2025on}.

In a realization of a classical random walk, the walker follows a single trajectory, with the direction of each step determined probabilistically at every time step. In contrast, a quantum walk evolves as a superposition of all possible paths, allowing them to interfere with each other. Consequently, while individual realizations of a classical random walk are stochastic, the probability distribution of a quantum walk (Eq.~(\ref{EqProbabilityQuantumWalk})) is determined deterministically from its unitary evolution, with randomness arising only upon measurement.

\subsection{Quantum walk model for option pricing}
The price $C$ of a European call-type option with strike price $K$ and time to expiration $T$ can be priced using the following formula
\begin{equation}     \label{EqOptionPrice}
    C = \exp( - r T) \int_{K}^{+ \infty} (S_T - K ) p(S_T) \textrm{d}S_T ~, 
\end{equation}
where $r$ is the risk-free interest rate and $p(S_T)$ is the probability density of the underlying asset price $S_T \equiv S(t=T)$ at expiration~\citep{hull2018options}. Equation~(\ref{EqOptionPrice}) can also be used to price American call options on non-dividend-paying stocks, since early exercise is never optimal in this case. There are two reasons for this~\citep{hull2018options}. First, holding the option provides insurance against a decline in the stock price below the strike price. Second, delaying exercise allows the holder to postpone payment of the strike price and therefore benefit from the time value of money. Since there are no dividends, there is no income from holding the stock that would be forgone by delaying exercise. Consequently, an American call option on a non-dividend-paying stock is equivalent to a European call option.

The key ingredient of Eq.~(\ref{EqOptionPrice}) is the probability density $p(S_T)$. Multiple modeling assumptions can be adopted for the dynamics of the underlying asset. A common description of the underlying dynamics of the asset, for instance in the Black--Scholes model, is geometric Brownian motion~\citep{ziemann2021physics, BlackScholes1973pricing}
\begin{equation}      \label{EqGeometricBrownianMotion}
    \textrm{d}S(t) = \mu S(t) \textrm{d}t + \sigma S(t) \textrm{d}W(t) ~,
\end{equation}
where a positive drift rate $\mu$ is complemented by Gaussian fluctuations through the Wiener process $W(t)$, with $\sigma$ denoting the volatility parameter~\citep{ziemann2021physics, BlackScholes1973pricing}.

In the quantum walk model, the Wiener process $W(t)$ is substituted with a quantum walk process $Q(t)$
\begin{equation}     \label{EqQuantumDiffusion}
    \textrm{d}S(t) = \mu S(t) \textrm{d}t + \sigma S(t) \bigl[ f(t) \textrm{d}Q(t) \bigr]~.
\end{equation}
The function $f(t)$ controls the long-term diffusion properties of the asset price evolution, namely to account for the ballistic diffusion property of the quantum walk by setting $f(t) \propto t^{-1/2}$. More details can be found in Refs.~\citep{debacker2025on, debacker2026characterizing}. 

Upon applying the quantum walk model to option pricing, it is assumed that the evolution of the underlying asset price up to expiration can be modeled by Eq.~(\ref{EqQuantumDiffusion})
\begin{equation}
    \int_{0}^{T} \frac{\textrm{d}S(t)}{S(t)} = \mu \int_{0}^{T} \textrm{d}t + \sigma \int_{0}^{T} f(t) \textrm{d}Q(t) ~,
\end{equation}
which after evaluating the first two integrals leads to
\begin{equation}    \label{EqLogarithmicReturn}
    \ln{\frac{S_T}{S_0}} = \mu T + \sigma \int_{0}^{T} f(t) \textrm{d}Q(t) ~, 
\end{equation}
with $S_T \equiv S(t=T)$ and $S_0 \equiv S(t=0)$. The left-hand side is the logarithmic return over the time to expiration $T$. The right-hand side shows that the logarithmic return is distributed according to a quantum walk distribution, with the first term representing a horizontal translation and $\sigma$ setting the scale.

Exponentiating Eq.~(\ref{EqLogarithmicReturn}) and substituting it into Eq.~(\ref{EqOptionPrice}) shows that the drift rate $\mu$ and the discount rate $r$ enter the option price through their difference $\mu - r$, which can therefore be replaced with an effective parameter $\mu_{\text{eff}}$. However, since drift can be incorporated into the quantum walk through the asymmetry controlled by the coin and initial condition parameters in Eqs.~(\ref{EqInitialCondition}) and (\ref{EqSU2coinDefinition}), we can set $\mu_{\text{eff}}=0$ without sacrificing the model's ability to capture drift. This is a notable advantage of the quantum walk framework, as drift can be naturally accounted for through the breaking of the symmetry between positive and negative increments.

\section{Methodology}    \label{Section:Methodology}
In this section, the methodology to fit empirical option pricing curves using probability distributions resulting from discrete-time quantum walks is detailed. We analyzed 612 option pricing curves $C(K)$ of American call options across 49 stocks that did not pay dividends at the time the data were retrieved. The option prices correspond to mid prices, calculated as the average of the bid and ask prices. Table~\ref{table:data} provides an overview of the analyzed assets. All stocks have been included in the S\&P 500 index at some point in their history and span 11 different sectors, with `Computers and Technology' and `Medical' being the most represented. No additional data selection criteria were applied beyond the inclusion of the stocks in the S\&P 500 index at some point in their history and the absence of dividend payments at the time of data retrieval. The time to expiration of the analyzed option pricing curves ranges from one day to 920 days. The data were retrieved from \url{https://www.barchart.com/} on June 10, 11, and 12, 2026.

The goal is to reproduce the empirical $C(K)$ curves at various times to expiration using Eqs.~(\ref{EqOptionPrice}) and (\ref{EqLogarithmicReturn}), with the price distribution $p(S_T)$ generated by a discrete-time quantum walk serving as the underlying diffusion process. A key objective is to identify the quantum walk parameters that provide the best fit to the empirical $C(K)$ curves. As previously mentioned, the flexibility of the quantum walk allows drift to be incorporated through the parameterization of the quantum coin toss operator and the initial coin state. The initial condition parameter $\phi$ is set to zero, as variation of $\phi$ provided no substantial improvement in the quality of the fit. Moreover, since the overall shape of a quantum walk probability distribution is not significantly affected by varying the number of time steps $n$, $n$ is set to 100. Only the width of the distribution in Eq.~(\ref{EqProbabilityQuantumWalk}) is effectively impacted by varying $n$, which can be adjusted for by rescaling the position coordinates~\citep{debacker2025on}. In this context, $n = 100$ corresponds to a representative number of time steps that can capture all relevant features of the probability distribution. More details on this handling of the number of time steps $n$ can be found in Ref.~\citep{debacker2026characterizing}. These parameter choices reduce the dimensionality of the fitting problem without substantial loss in the expressivity of the quantum walk model.

The optimal parameter set ($\theta$, $\eta$, $\omega$, $\sigma$) is determined by minimizing the mean squared error (MSE) between the model and empirical option pricing curve $C(K)$ at the $N$ discrete values of $K$
\begin{equation}
    \text{MSE} = \frac{1}{N} \sum_{i=1}^{N} \bigl( C_\text{e}(K_i) - C_{\text{QW}}(K_i) \bigr)^2~.
\end{equation}
Here, $C_\text{e}(K_i)$ is the empirical option price at strike price $K_{i \in \{1, \ldots, N\}}$, and $C_{\text{QW}}(K_i)$ is the option price predicted by the fitted quantum walk model at strike price $K_i$. It should be noted that the probability distributions resulting from discrete-time quantum walks do not admit a closed-form analytical expression, which precludes the use of likelihood-based methods. The MSE is minimized over the parameter space ($\theta$, $\eta$, $\omega$, $\sigma$) using steepest-ascent hill climbing, which is a local search optimization algorithm~\citep{russell2010artificial}. The procedure begins with a coarse sampling of the parameter space, from which the parameter values yielding the lowest MSE are selected as the initial estimate. At each iteration, the algorithm evaluates the MSE at nearby parameter values and updates the current estimate to the best-performing parameter combination. The search is repeated with progressively finer parameter resolutions until the optimal parameter values are determined to a precision of $10^{-5}$ for ($\theta$, $\eta$, $\omega$) and $10^{-8}$ for $\sigma$.

We compare, in terms of the MSE, the performance of the quantum walk model (Eq.~(\ref{EqQuantumDiffusion})) with a model where the diffusion process of the underlying asset produces a Gaussian probability profile. Gaussian dynamics provide a natural benchmark as they represent the predominant assumption for long-term asset price evolution in option pricing, as exemplified by the Black--Scholes model and the conventional computation of implied volatility~\citep{BlackScholes1973pricing}. To ensure a fair comparison with the quantum walk, we use a classical random walk to generate the Gaussian underlying dynamics, as both evolve in discrete time steps. We let both models use the same number of time steps $n = 100$. Upon adopting the classical random walk, the drift rate $\mu$ and volatility parameter $\sigma$ are fitted (Eq.~(\ref{EqGeometricBrownianMotion})). 

\section{Results}     \label{Section:Results}
\begin{figure}[htbp]
\begin{center}
\includegraphics[width=0.5\textwidth,height=2cm,keepaspectratio,angle=0,scale=7]{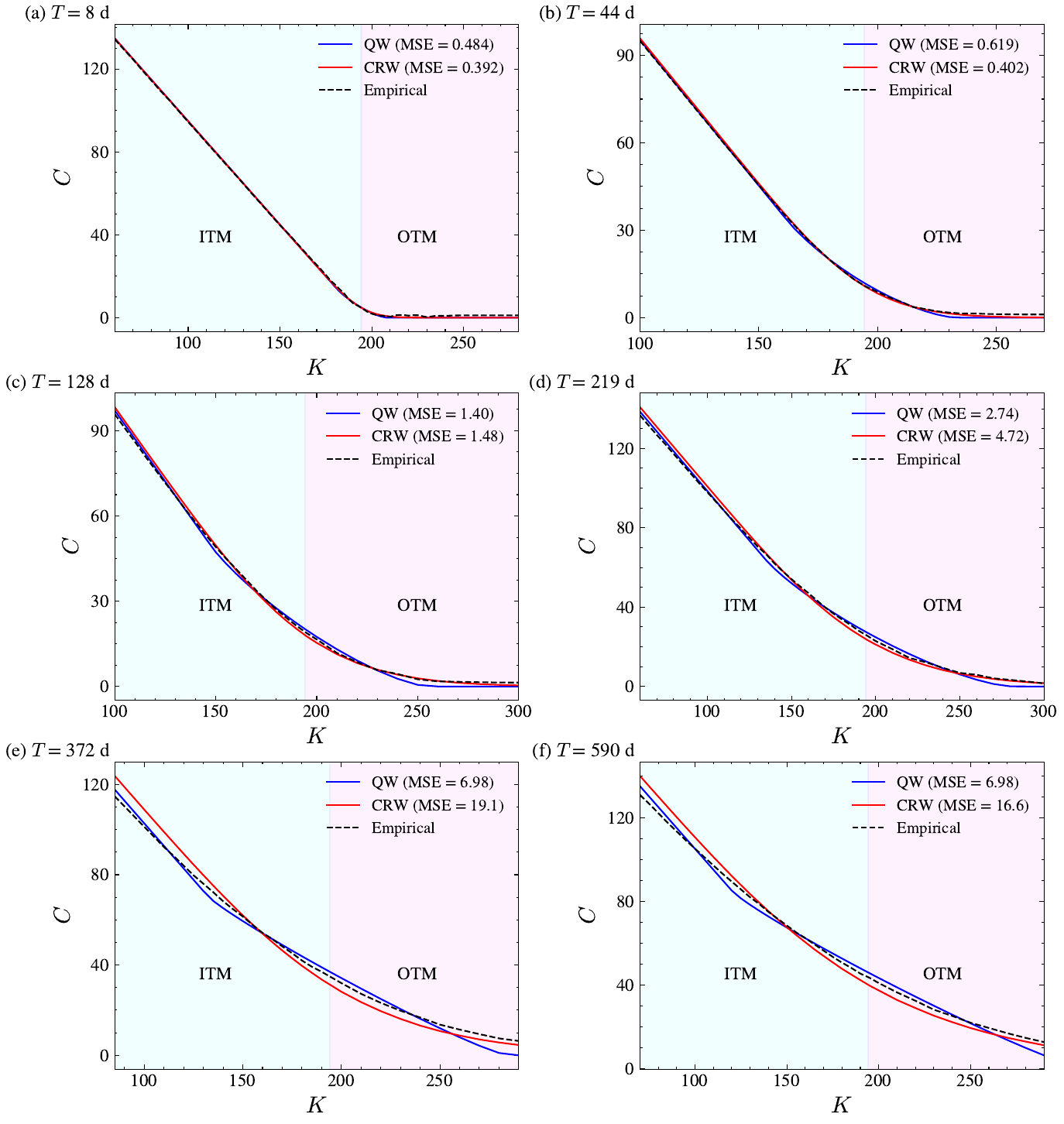}
\caption{\em Quantum walk (QW) and classical random walk (CRW) fits of the empirical option pricing curves $C(K)$ of the asset BIIB for six selected values of the time to expiration $T$. The ``current'' price $S_0$ of the underlying stock is equal to $\$194.24$, marking the boundary between the in-the-money (ITM) region in cyan and out-of-the-money (OTM) region in magenta.}
\label{FigureOptionPricingCurvesBIIB}
\end{center}
\end{figure}

\begin{figure}[htbp]
\begin{center}
\includegraphics[width=0.5\textwidth,height=2cm,keepaspectratio,angle=0,scale=7]{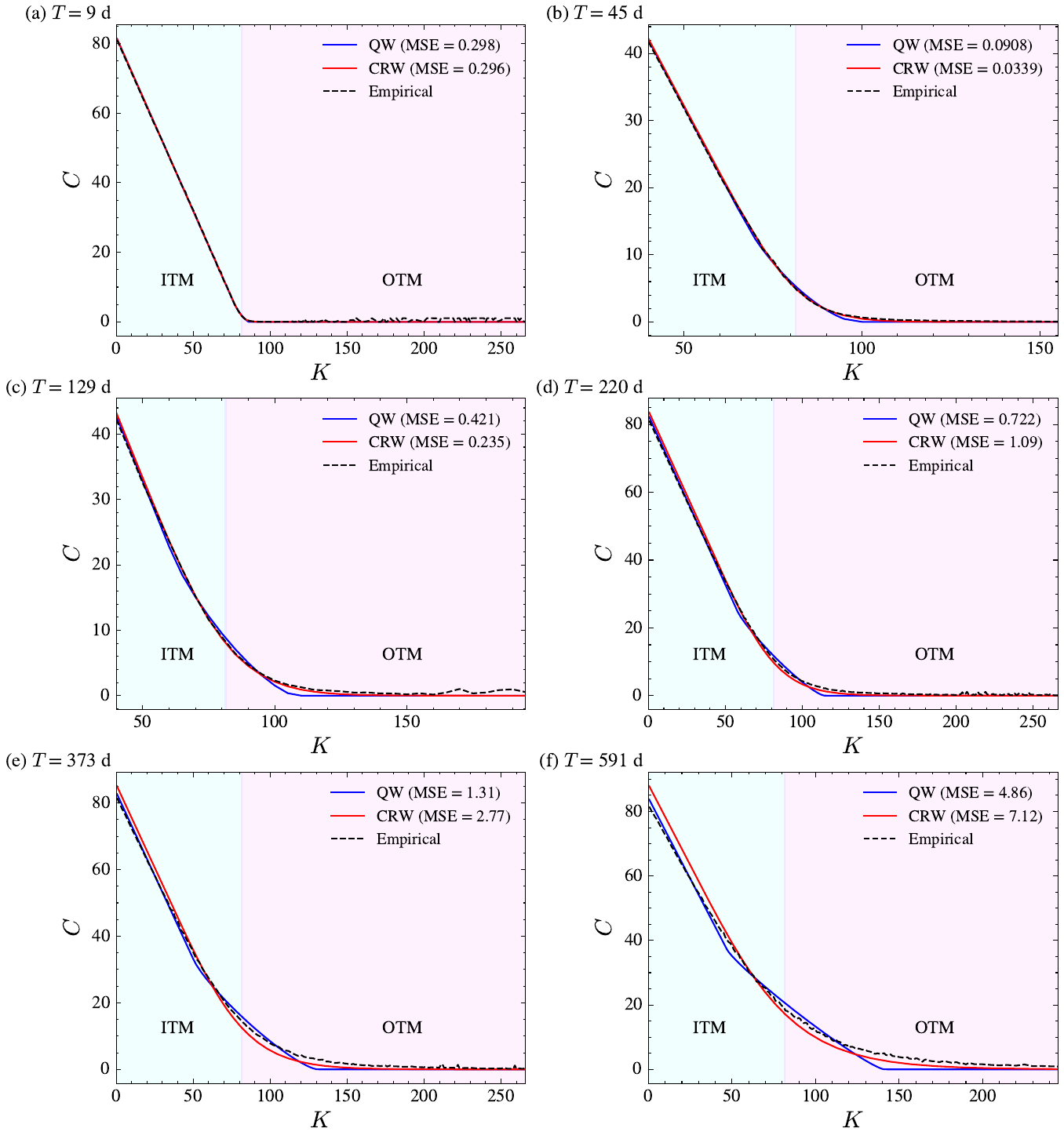}
\caption{\em Quantum walk (QW) and classical random walk (CRW) fits of the empirical option pricing curves $C(K)$ of the asset NFLX for six selected values of the time to expiration $T$. The ``current'' price $S_0$ of the underlying stock is equal to $\$81.41$, marking the boundary between the in-the-money (ITM) region in cyan and out-of-the-money (OTM) region in magenta.}
\label{FigureOptionPricingCurvesNFLX}
\end{center}
\end{figure}

\begin{figure}[htbp]
\begin{center}
\includegraphics[width=0.5\textwidth,height=2cm,keepaspectratio,angle=0,scale=4]{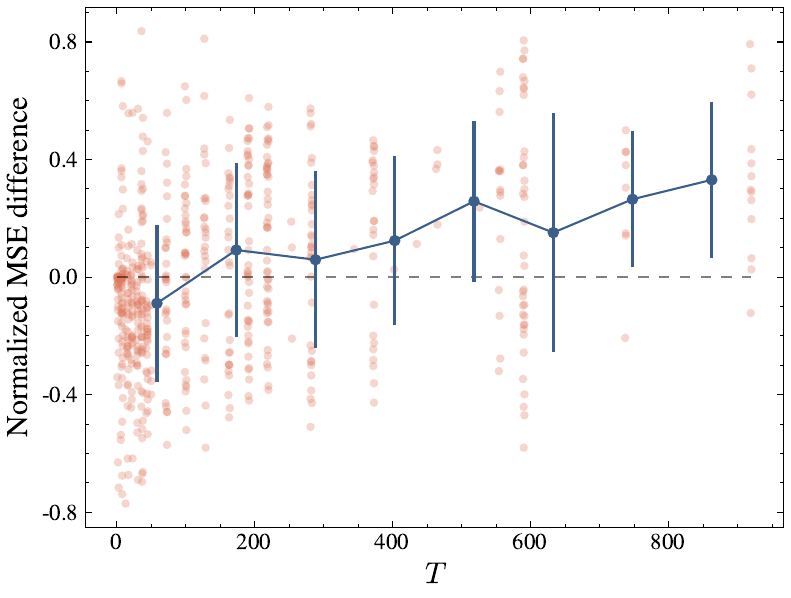}
\caption{\em The normalized difference in MSE between the classical random walk model and the quantum walk model (Eq.~(\ref{EqNormalizedMSEDifference})) as a function of time to expiration $T$ (in days) across all analyzed assets. The range of $T$ is divided into eight equidistant bins, within which the mean (blue solid circles) and standard deviation are computed. The dashed horizontal line corresponds to equal MSE values for the two models.}
\label{FigureNormalizedMSEDifference}
\end{center}
\end{figure}

Following the methodology outlined in the previous section, the quantum walk model is fitted independently to each of the 612 empirical option pricing curves $C(K)$, with each curve corresponding to a specific time to expiration for a given stock. Figures~\ref{FigureOptionPricingCurvesBIIB} and \ref{FigureOptionPricingCurvesNFLX} are exemplary of the methodology and show the resulting fits for six different times to expiration of the assets BIIB (Biogen Inc, Medical sector) and NFLX (Netflix Inc, Consumer Discretionary sector), respectively. They serve as representative assets drawn from two different sectors. The displayed values of $T$ in Figs.~\ref{FigureOptionPricingCurvesBIIB} and \ref{FigureOptionPricingCurvesNFLX} were selected from the available data set and are intended to illustrate how the performance of the model evolves with increasing time to expiration. A comprehensive assessment of the performance of the quantum walk model relative to the classical model across all analyzed assets will be presented in Fig.~\ref{FigureNormalizedMSEDifference}.

For the shortest time to expiration $T$ shown in Fig.~\ref{FigureOptionPricingCurvesBIIB}(a), the quantum walk model does not outperform the classical random walk model. The same conclusion holds for $T = 44~\text{days}$ (Fig.~\ref{FigureOptionPricingCurvesBIIB}(b)). For these shorter time scales, using the more expressive quantum walk model offers no considerable advantage. However, starting from $T = 128~\text{days}$, the quantum walk model outperforms the classical model, a trend that becomes more pronounced as $T$ increases (Figs.~\ref{FigureOptionPricingCurvesBIIB}(e-f)). The major shortcomings of the classical random walk model are the overpricing of in-the-money options and the underpricing of both at-the-money options and out-of-the-money options. The quantum walk model provides a substantially better fit for the in-the-money region. Although it slightly overprices at-the-money options and underprices far out-of-the-money options, its overall performance is noticeably better than that of the classical model.

The trends observed for NFLX in Fig.~\ref{FigureOptionPricingCurvesNFLX} are very similar to those observed for BIIB (Fig.~\ref{FigureOptionPricingCurvesBIIB}). For short times to expiration, the quantum walk provides no added value over the classical model, whereas it starts to outperform the classical random walk from approximately $T=220$ days onward for NFLX. The quantum walk provides a better fit in the in-the-money region, although some deviations remain, including overpricing at-the-money options and underpricing far out-of-the-money options. Nevertheless, the quantum walk consistently achieves lower MSE values than the classical random walk for longer times to expiration.

Figures~\ref{FigureOptionPricingCurvesBIIB} and \ref{FigureOptionPricingCurvesNFLX} illustrate the performance of the quantum walk framework for modeling option prices at longer time scales, as demonstrated for two representative examples (BIIB and NFLX). The performance across all 612 investigated option pricing curves is summarized in Fig.~\ref{FigureNormalizedMSEDifference}. It shows the normalized difference in MSE between the classical random walk (CRW) model and the quantum walk (QW) model
\begin{equation}    \label{EqNormalizedMSEDifference}
    -1 \leq \frac{\text{MSE}_{\text{CRW}} - \text{MSE}_{\text{QW}}}{\text{MSE}_{\text{CRW}} + \text{MSE}_{\text{QW}}} \leq +1
\end{equation}
as a function of time to expiration $T$ for all analyzed assets. Positive values of this measure indicate that the quantum model outperforms the classical one. For $T \lesssim 200~\text{days}$, the quantum walk model clearly does not provide an improvement over the classical random walk model. The true potential of the quantum walk model lies in its application to longer times to expiration, where the quantum walk model increasingly outperforms the classical one, with superior performance observed in $67.72 \% $ of the cases with $T \geq 200~\text{days}$. The relative reduction $R$ in MSE of the quantum walk model compared to the classical model, defined by
\begin{equation}
R = \frac{\text{MSE}_{\text{CRW}} - \text{MSE}_{\text{QW}}}{\text{MSE}_{\text{CRW}}} ~,
\end{equation}
has a median of 31.74\% across all option pricing curves with $T \geq 200~\text{days}$. For even longer times to expiration $T \geq 700~\text{days}$, the quantum walk model achieves the lowest MSE in 90.48\% of the cases, with a median $R$ of 46.68\%.

To further substantiate the improved performance of the quantum walk model at longer time scales, a one-sided Wilcoxon signed-rank test was performed on the paired differences in MSE for option pricing curves with a time to expiration of at least 200 days~\citep{wilcoxon1945individual}. The null hypothesis $H_0$ states that the median difference in MSE between the quantum walk and classical models ($\text{MSE}_{\text{QW}} - \text{MSE}_{\text{CRW}}$) is zero or greater, while the alternative hypothesis $H_1$ states that the median difference is negative. The test yielded a Wilcoxon statistic $W^{+} = 4369$ (the sum of the ranks of the positive differences) and a $p$-value of $4.68\times10^{-10}$. This provides strong statistical evidence that the quantum walk model achieves lower MSE values than the classical model at longer time scales.

This observation is consistent with the findings in Ref.~\citep{debacker2026characterizing}, where it was shown that long-term return distributions can be adequately characterized by discrete-time quantum walk distributions, whereas the quantum walk offered no apparent advantage at shorter time scales. A similar trend with respect to the dependence on the time scale is found for option pricing.

\begin{figure}[htbp]
\begin{center}
\includegraphics[width=0.5\textwidth,height=2cm,keepaspectratio,angle=0,scale=5.2]{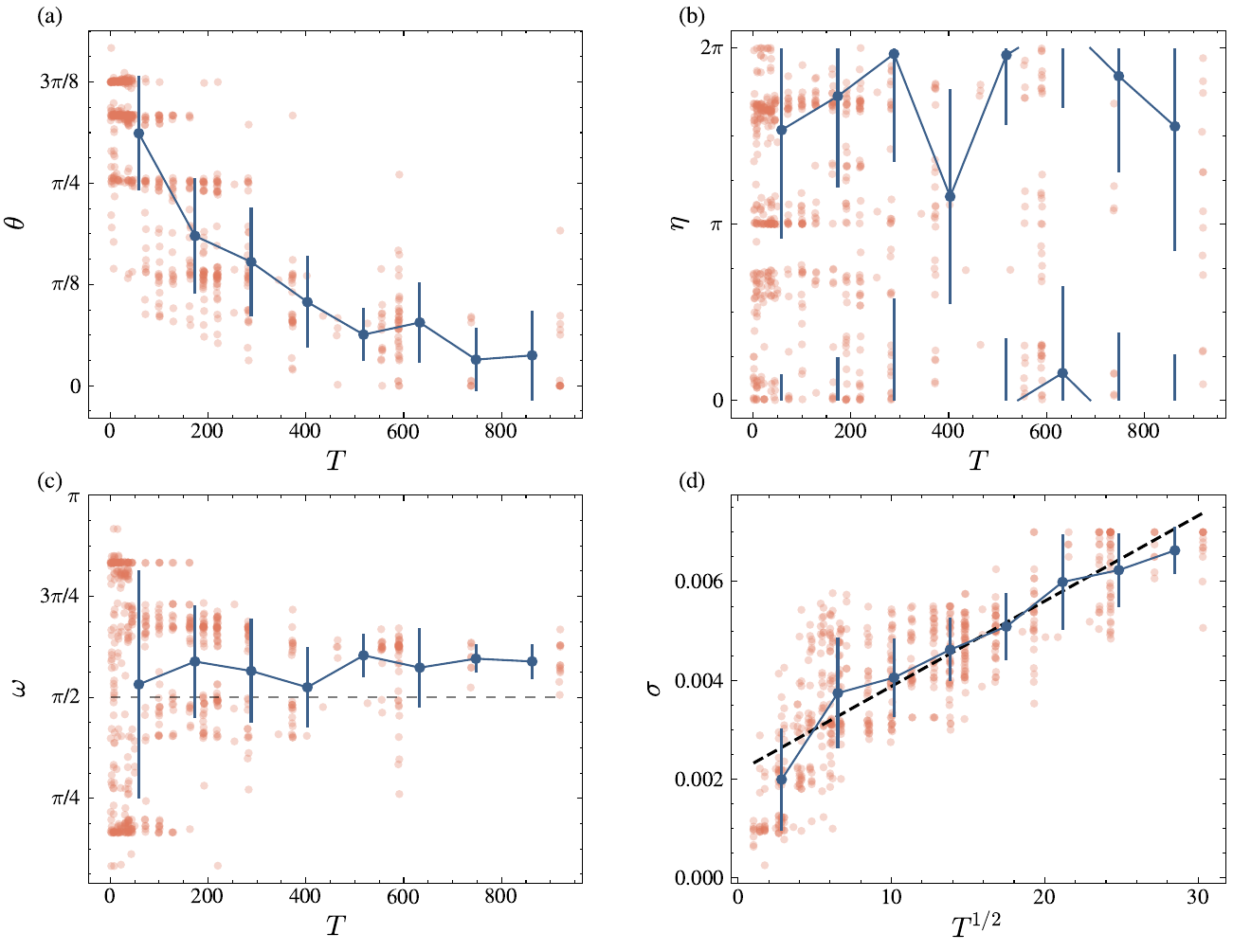}
\caption{\em (a)-(c) The extracted quantum walk model parameters ($\theta$, $\eta$, $\omega$) as a function of time to expiration $T$ across all analyzed assets. The range of $T$ is divided into eight equidistant bins, within which the circular mean (blue solid circles) and circular standard deviation are computed. The dashed horizontal line in panel (c) corresponds to initial states in which the up and down components are equally weighted. (d) The extracted quantum walk model parameter $\sigma$ as a function of $T^{1/2}$ across all analyzed assets. The range of $T^{1/2}$ is divided into eight equidistant bins, within which the mean (blue solid circles) and standard deviation are computed. The dashed line corresponds to a linear least-squares fit to the individual data points.}
\label{FigureEvolutionParameters}
\end{center}
\end{figure}

Figure~\ref{FigureEvolutionParameters} displays the dependence of the fitted parameters ($\theta$, $\eta$, $\omega$, $\sigma$) on the time to expiration $T$ across all analyzed assets, where $\sigma$ is plotted as a function of $T^{1/2}$. The range $1 \leq T \leq 920~\text{days}$ is divided into eight equal bins (in $T$ for ($\theta$, $\eta$, $\omega$), and in $T^{1/2}$ for $\sigma$), and the mean parameter value and standard deviation are computed within each bin. Note that the angular parameters ($\theta$, $\eta$, $\omega$) are characterized using the circular mean and circular standard deviation. The standard deviations quantify the variability of the fitted parameters across the different assets. The fitted parameters show a consistent dependence on the time to expiration, with clear trends emerging across the different time scales.

Figure~\ref{FigureEvolutionParameters}(a) shows that the coin parameter $\theta$ decreases with increasing $T$. Since $\theta$ controls the mixing between the up and down components in the coin dynamics (Eq.~(\ref{EqSU2coinDefinition})), this trend indicates a systematic change in the relative weighting of the two components at longer time scales. Specifically, there is a reduced degree of mixing between the up and down components in the coin dynamics for longer times to expiration. From a financial perspective, this suggests that the modeled price dynamics become more persistent at longer times to expiration, with less redistribution between the two underlying directional components. In contrast, the coin parameter $\eta$ (Fig.~\ref{FigureEvolutionParameters}(b)) exhibits less systematic behavior, spanning almost the entire allowed range $[0,2\pi[$, although its circular mean is generally found in the vicinity of zero. Note that $\eta = 0$ corresponds to a quantum coin toss operator with purely real elements. The coin parameter $\eta$ determines the relative phase between the up and down components, but its intuitive interpretation is not immediately apparent. The initial condition parameter $\omega$ in Fig.~\ref{FigureEvolutionParameters}(c) shows a wide range of values at the shortest time scales. However, it converges to a value of $\omega \approx 9 \pi / 16$ for larger values of $T$, corresponding to an initial coin state where the up and down components are almost equally weighted (Eq.~(\ref{EqInitialCondition})). This is consistent with the initial condition proposed in Refs.~\citep{orrell2020quantummathsbook, orrell2021quantumwalkarticle}, providing empirical support for the assumption made in these studies. This finding also implies that the asymmetry in the distribution $p(S_T)$ is mainly controlled by the coin parameters ($\theta$, $\eta$). In Fig.~\ref{FigureEvolutionParameters}(d), the parameter $\sigma$ is shown as a function of $T^{1/2}$ for all analyzed assets. The parameter $\sigma$ controls the scale of the quantum walk distribution $P_j(n=100)$, matching it to the scale of the expected price changes of the underlying assets over the time scale $T$. A linear fit to the individual data points is broadly consistent with the expected $\sigma \propto T^{1/2}$ scaling~\citep{hull2018options}. In summary, the parameter trends over the 49 assets in Fig.~\ref{FigureEvolutionParameters} provide a useful indication of the most relevant regions of parameter space when fitting the quantum walk model for a given value of $T$.

To further explore the information contained in the fitted quantum walk distributions, we examine selected entropic measures to assess their relation to financial uncertainty and risk, as entropy can provide insights into market stability and volatility~\citep{dionisio2006econophysics, sheraz2015entropy, bentes2016entropy, gradojevic2017predicting, drzazga2023entropy}. The quantum formulation of the model provides access to quantum information measures like the entropy of entanglement that cannot be applied in a purely classical model. Before defining the entropy of entanglement, we first briefly introduce the von Neumann entropy and the reduced density matrix for the coin degree of freedom.

The von Neumann entropy $S$ of a quantum system with density matrix $\rho$ is defined as
\begin{equation}
    S = - \mathrm{tr}(\rho \ln{\rho}) = - \sum_{i} \lambda_i \ln{\lambda_i} ~,
\end{equation}
with $\lambda_i$ the eigenvalues of $\rho$~\citep{abal2006quantum}. For the discrete-time quantum walk, the reduced coin density matrix $\rho_{\text{C}}$ at time step $n$ is obtained by tracing out the position degree of freedom
\begin{equation} \label{EqCoinDensityMatrix}
    \rho_{\text{C}} = \mathrm{tr}_{j}(\rho) = \begin{pmatrix}
  \alpha & \beta \\ 
  \beta^{*} & \gamma
\end{pmatrix}~,
\end{equation}
where $\alpha = \sum_{j=-n}^{+n} |a_{j}(n)|^2 \in \mathbb{R}$, $\beta = \sum_{j=-n}^{+n} a_{j}(n) b_{j}^{*}(n) \in \mathbb{C}$, and $\gamma = \sum_{j=-n}^{+n} |b_{j}(n)|^2 \in \mathbb{R}$. The entropy of entanglement $S_{\text{E}}$ is then given by the von Neumann entropy of the reduced coin density matrix $\rho_{\text{C}}$
\begin{equation}    \label{EqEntropyOfEntanglement}
    S_{\text{E}} = - \mathrm{tr}(\rho_{\text{C}} \ln{\rho_{\text{C}}}) = - \lambda_{+} \ln{\lambda_{+}} - \lambda_{-} \ln{\lambda_{-}} ~,
\end{equation}
with the eigenvalues
\begin{equation}
    \lambda_{\pm} = \frac{1}{2} \left( 1 \pm \sqrt{1 - 4 \left( \alpha \gamma - |\beta|^2 \right)} \right) ~.
\end{equation}
The measure $S_{\text{E}}$ quantifies the degree of entanglement between the position and coin subsystems. 

\begin{figure}[htbp]
\begin{center}
\includegraphics[width=0.5\textwidth,height=2cm,keepaspectratio,angle=0,scale=5.2]{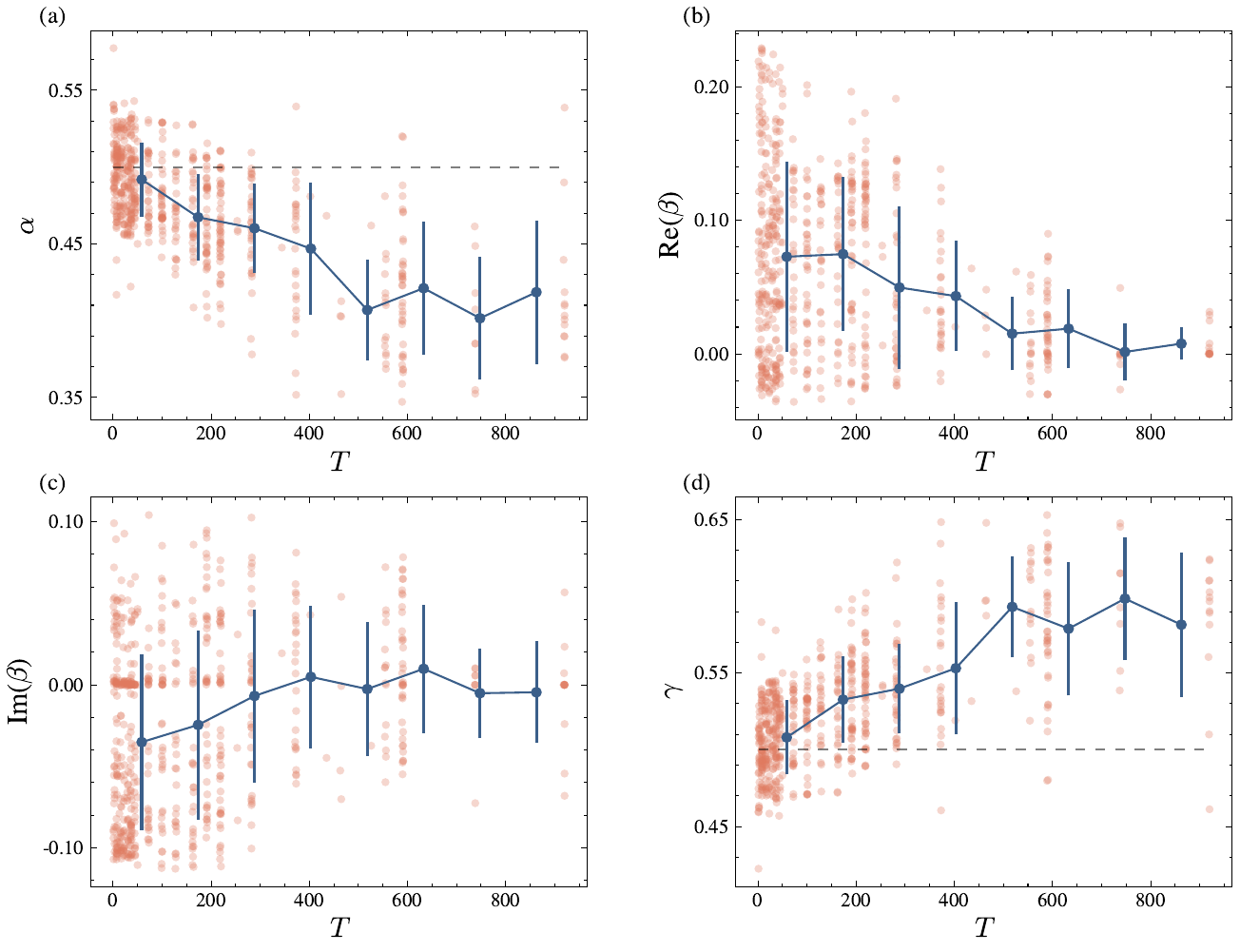}
\caption{\em The elements of the coin density matrix $\rho_{\text{C}}$ (Eq.~(\ref{EqCoinDensityMatrix})) as a function of time to expiration $T$ across all analyzed assets. The range of $T$ is divided into eight equidistant bins, within which the mean (blue solid circles) and standard deviation are computed. The dashed horizontal line in panels (a) and (d) corresponds to equal contributions from the up and down components to the total probability.}
\label{FigureDensityMatrixEvolution}
\end{center}
\end{figure}

Figure~\ref{FigureDensityMatrixEvolution} shows how the elements of the coin density matrix ($\alpha$, $\mathrm{Re}(\beta)$, $\mathrm{Im}(\beta)$, $\gamma$) vary with the time to expiration $T$ across all 49 analyzed assets. The most notable observation is the decrease in $\alpha$ with increasing $T$, accompanied by a corresponding increase in $\gamma = 1 - \alpha$. This indicates a decreasing contribution of the up component at longer time scales. Both $\mathrm{Re}(\beta)$ and $\mathrm{Im}(\beta)$ exhibit substantially more variability across the analyzed assets. $\mathrm{Re}(\beta)$ predominantly takes positive values, with a slight decreasing trend for increasing $T$, whereas $\mathrm{Im}(\beta)$ remains centered primarily around zero. The observed trends in Fig.~\ref{FigureDensityMatrixEvolution} were verified to be robust against variations in $n$. Indeed, increasing $n$ from 100 to 200 shifts the bin means by at most 0.150 times the standard deviation within the corresponding bin (0.150 for $\alpha$ and $\gamma$, 0.145 for $\mathrm{Re}(\beta)$, and 0.126 for $\mathrm{Im}(\beta)$), where the maximum is taken over the eight bins in $T$ and the standard deviation is that of the values in the bin at $n=100$. This provides further support for fixing $n$ in the fitting procedure.

\begin{figure}[htbp]
\begin{center}
\includegraphics[width=0.5\textwidth,height=2cm,keepaspectratio,angle=0,scale=2.8]{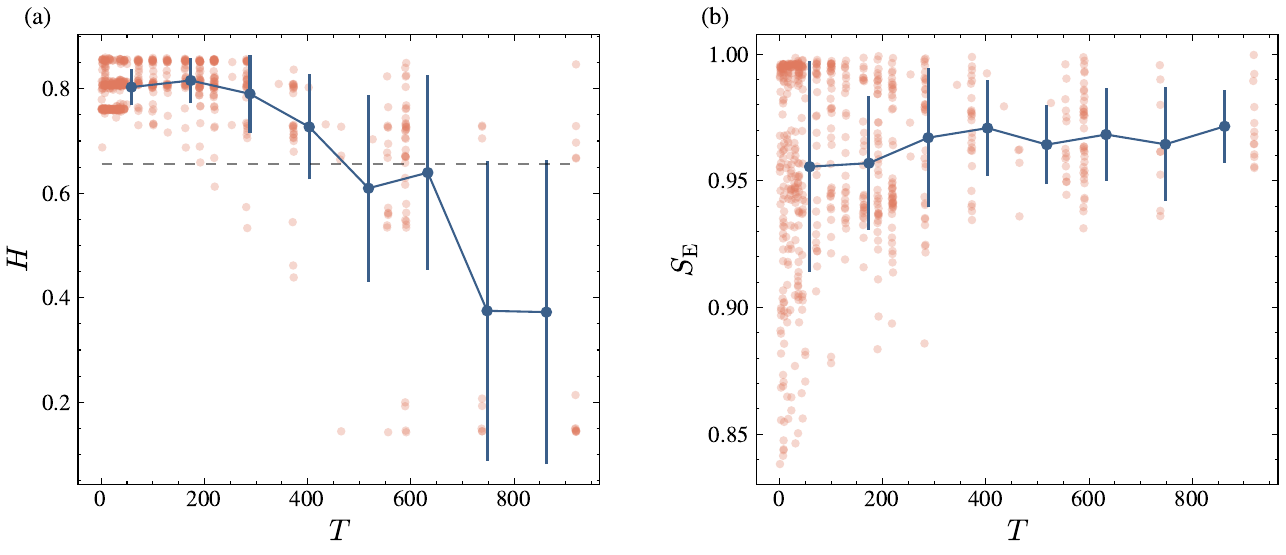}
\caption{\em (a) The normalized Shannon entropy $H$ (Eq.~(\ref{EqShannonEntropy})) and (b) the normalized entropy of entanglement $S_{\text{E}}$ (Eq.~(\ref{EqEntropyOfEntanglement})) of the fitted quantum walk distributions as a function of time to expiration $T$ across all analyzed assets. The range of $T$ is divided into eight equidistant bins, within which the mean (blue solid circles) and standard deviation are computed. The dashed horizontal line in panel (a) represents the normalized Shannon entropy of the corresponding classical random walk distribution.}
\label{FigureEntropyEvolution}
\end{center}
\end{figure}

Having examined the information content of the coin subsystem, we next consider the position subsystem, which represents movements in the underlying asset price. Figure~\ref{FigureEntropyEvolution}(a) shows the dependence on $T$ of the normalized Shannon entropy~\citep{shannon1948mathematical}
\begin{equation}    \label{EqShannonEntropy}
    H = \frac{-1}{\ln(n + 1)} \sum_{j = - n}^{+n} P_{j}(n) \ln{P_{j}(n)} ~,
\end{equation}
where the denominator is the Shannon entropy of the uniform distribution over the $n+1$ accessible positions after $n$ time steps, as imposed by the parity constraint of the quantum walk. Figure~\ref{FigureEntropyEvolution}(b) shows the dependence on $T$ of the entropy of entanglement $S_{\text{E}}$, normalized by its maximal attainable value of $\ln{2}$. Increasing $n$ from 100 to 200 shifts the bin means of $H$ and $S_{\text{E}}$ by at most 0.417 and 0.070 times the standard deviation within the corresponding bin, respectively, where the maximum is taken over the eight bins in $T$ and the standard deviation is that of the values in the bin at $n=100$. For $H$, the shift of any bin mean amounts to at most 2.18 
\% of the bin mean at $n=100$, and for $S_{\text{E}}$ to at most 0.20\%. We therefore conclude that the observed patterns in Fig.~\ref{FigureEntropyEvolution} are robust against variations in $n$.

The Shannon entropy reflects the uncertainty in the expected price changes and can therefore be interpreted as an indicator of financial risk. A slight decreasing trend is observed with increasing $T$, suggesting that the probability distributions $p(S_T)$ tend to become more concentrated at longer time scales. However, the variability across assets increases substantially for $T \gtrsim 500~\text{days}$. This indicates that the level of uncertainty in the modeled price changes becomes increasingly asset-dependent at longer time scales, and that no universal trend in the Shannon entropy can be established from the data set used in this work. The entropy of entanglement $S_{\text{E}}$ increases with $T$, which indicates that the long-term price dynamics exhibit stronger coupling between the position and internal coin degrees of freedom. From a financial perspective, the increasing entropy of entanglement indicates that the modeled price changes, represented by the position subspace, become more strongly correlated with the internal coin dynamics at longer times to expiration. This suggests that the quantum walk increasingly exploits its distinctive quantum features to characterize the expected price movements. The emergence of stronger quantum correlations coincides with the improved performance of the quantum walk at longer times to expiration (see Fig.~\ref{FigureNormalizedMSEDifference}), suggesting that these quantum features of the model contribute to a more accurate characterization of empirical option pricing curves.

\section{Conclusions}     \label{Section:Conclusions}
Accurate long-term option pricing is crucial for the reliable valuation and risk management of options with extended times to expiration ranging from months to years. We characterized empirical option prices using discrete-time quantum walks as the diffusion process governing the price evolution of the underlying asset, and compared the performance to that of the classical random walk. For short times to expiration, the added complexity of the quantum walk model does not offer a considerable advantage over the classical model. However, for times to expiration exceeding 200 days, the quantum walk model provides a substantially better fit to the empirical option pricing curves than the classical model. The results are in agreement with earlier findings that showed that asymmetric and bimodal long-term return distributions can be adequately characterized by quantum walks~\cite{debacker2026characterizing}. At shorter time scales, the quantum walk framework likewise provided no added value in modeling financial return distributions.

A key advantage of the quantum walk model is its ability to incorporate drift through the asymmetry controlled by its parameters. The evolution of the fitted parameters with time to expiration provides insight into how the underlying dynamics change across time scales, and offers guidance for the parameter search upon analyzing new data sets. We also investigated whether the fitted parameters showed systematic clustering across the 11 sectors represented in the data set (see Table~\ref{table:data}), but no clear conclusions could be drawn. Future work could investigate this further using a larger data set with more assets per sector, which may provide sufficient data to identify potential sector-dependent parameter patterns. An extended data set would also permit testing whether the fitted parameters can be associated with asset-specific indicators of financial health, market sentiment, and event-related risk. Finally, a quantum model also enables the use of quantum information-theoretic measures without direct classical counterparts. The increasing entropy of entanglement at longer times to expiration suggests that the improved performance of the quantum walk may be associated with stronger quantum correlations between the modeled price dynamics, represented by the position degree of freedom, and the internal coin dynamics.

In future work, decoherence effects can be introduced to investigate whether they improve the modeling at shorter times to expiration. Since decoherence gradually drives the quantum walk toward its classical counterpart, it may provide a mechanism to improve the modeling of option pricing curves with shorter times to expiration, albeit at the cost of introducing an additional parameter~\citep{debacker2025on}. This would offer the prospect of a unified quantum walk framework for both near-term and long-term options.

\appendix
\section{Data}    \label{Sec:Appendix}
Table~\ref{table:data} provides an overview of the analyzed assets, presenting their ticker, full name, and sector, as listed on \url{https://www.barchart.com/}. The data set was obtained on June 10, 11, and 12, 2026.

\begin{longtable}{lll}
\hline
\textbf{Ticker} & \textbf{Full name} & \textbf{Sector} \\
\hline
\endfirsthead

\hline
\textbf{Ticker} & \textbf{Full name} & \textbf{Sector} \\
\hline
\endhead
ADBE & Adobe Systems Inc & Computers and Technology \\
ADSK & Autodesk Inc & Computers and Technology \\
AKAM & Akamai Technologies & Computers and Technology \\
AMD & Adv Micro Devices & Computers and Technology \\
AMZN & Amazon.com Inc & Retail-Wholesale \\
ANET & Arista Networks Inc & Computers and Technology \\
APP & Applovin Corp Cl A & Business Services \\
AZO & Autozone & Retail-Wholesale \\
BA & Boeing Company & Aerospace \\
BIIB & Biogen Inc & Medical \\
BRK.B & Berkshire Hathaway Cl B & Finance \\
BSX & Boston Scientific Corp & Medical \\
CDNS & Cadence Design Sys & Computers and Technology \\
CHTR & Charter Communications & Consumer Discretionary \\
CMG & Chipotle Mexican Grill & Retail-Wholesale \\
CNC & Centene Corp & Medical \\
CPRT & Copart Inc & Business Services \\
CRWD & Crowdstrike Holdings & Computers and Technology \\
DLTR & Dollar Tree Inc & Retail-Wholesale \\
DVA & Davita Healthcare Partners & Medical \\
EW & Edwards Lifesciences Corp & Medical \\
FFIV & F5 Inc & Computers and Technology \\
FISV & Fiserv Inc & Business Services \\
HSIC & Henry Schein Inc & Medical \\
IDXX & Idexx Laboratories & Medical \\
ILMN & Illumina Inc & Medical \\
INCY & Incyte Corp & Medical \\
ISRG & Intuitive Surg Inc & Medical \\
IT & Gartner Inc & Business Services \\
KMX & Carmax Inc & Retail-Wholesale \\
MHK & Mohawk Industries & Consumer Discretionary \\
MNST & Monster Beverage Corp & Consumer Staples \\
MTD & Mettler-Toledo International & Medical \\
NFLX & Netflix Inc & Consumer Discretionary \\
ORLY & O'Reilly Automotive & Retail-Wholesale \\
PANW & Palo Alto Networks & Computers and Technology \\
PLTR & Palantir Technologies Cl A & Computers and Technology \\
QRVO & Qorvo Inc & Computers and Technology \\
RIG & Transocean Inc & Oils-Energy \\
SNPS & Synopsys Inc & Computers and Technology \\
TDC & Teradata Corp & Computers and Technology \\
TRIP & Tripadvisor Inc & Retail-Wholesale \\
TSLA & Tesla Inc & Auto-Tires-Trucks \\
UA & Under Armour Inc Cl C & Consumer Staples \\
UAA & Under Armour & Consumer Staples \\
UAL & United Airlines Holdings & Transportation \\
UBER & UBER Technologies Inc & Computers and Technology \\
VRTX & Vertex Pharmaceutic & Medical \\
WAT & Waters Corp & Medical \\  
\hline
\caption{Overview of the analyzed assets, including their ticker, full name, and sector, as listed on \url{https://www.barchart.com/}.} 
\label{table:data} \\
\end{longtable}

\section*{Declaration of Generative AI and AI-assisted technologies in the writing process}
During the preparation of this work, the authors used ChatGPT in order to enhance the readability of this work. After using this tool, the authors reviewed and edited the content as needed and take full responsibility for the content of the publication.

\section*{Declaration of competing interest}
The authors declare that they have no known competing financial interests or personal relationships that could have appeared to influence the work reported in this paper.

\section*{Acknowledgment}
This project was conducted with the support of the Special Research Fund of Ghent University (projects BOF/DOC/2023/103 and BOF/BAF/4y/24/1/018).

\section*{Data availability}
The data used in this study are available from Barchart (\url{https://www.barchart.com/}).

\bibliographystyle{elsarticle-num} 
\bibliography{cas-refs}

\end{document}